\documentclass[aps,prd,reprint,superscriptaddress,preprintnumbers,nofootinbib,amsmath,amssymb,10pt]{revtex4-2}

\usepackage{graphicx}
\usepackage{xcolor}
\usepackage{multirow}
\usepackage[normalem]{ulem}
\usepackage{hyperref}
\usepackage{orcidlink}
\usepackage{dcolumn}
\usepackage{bm}

\hypersetup{pdftitle={Scattering length for the $N-\pi$ system}}
\hypersetup{
  colorlinks=true,
  citecolor=blue,
  linkcolor=blue,
  urlcolor=blue
}

\begin{document}


\title{Determination of the $N\pi$ scattering
  lengths in the $I=\frac{1}{2}$ and $I=\frac{3}{2}$ channels with lattice QCD at physical pion mass}

\newcommand{\UCY}{Department of Physics,
University of Cyprus, P.O. Box 20537, 1678 Nicosia, Cyprus}
\newcommand{\CYI}{Computation-based Science and Technology Research Center,
The Cyprus Institute, 20 Kavafi Str., Nicosia 2121, Cyprus}

\author{Constantia Alexandrou} \affiliation{\UCY}\affiliation{\CYI}
\author{Giannis Koutsou} \affiliation{\CYI}
\author{Yan Li} \affiliation{\CYI}
\author{Srijit Paul}\affiliation{\UCY}
\author{Ferenc Pittler} \email[Corresponding author: ]{f.pittler@cyi.ac.cy}  \affiliation{\CYI}

\date{\today}

\begin{abstract}
We present a  lattice QCD determination of the
$S$-wave pion--nucleon scattering lengths in both the $I=\tfrac12$ and
$I=\tfrac32$ channels. These threshold observables test low-energy QCD
and provide input to dispersive analyses of the pion--nucleon sigma
term. We use a gauge ensemble generated at approximately physical 
pion mass by the MILC Collaboration with highly improved staggered
sea quarks and employ Wilson--clover valence quarks.
We extract the interaction energy shifts from correlated fits to ratios
of two-hadron and single-hadron correlation functions and convert 
them into
scattering lengths through the near-threshold finite-volume
expansion.
Complementary simultaneous fits incorporate single-hadron
excitations and finite-temporal-extent
contributions to investigate effects that may be concealed
by cancellations in the ratio. Determining both isospin channels constrains the isoscalar
scattering length and allows us to assess the statistical
precision required for a pion--nucleon sigma-term determination
through the Roy--Steiner relation.
\end{abstract}

\maketitle

\section{Introduction}

The interaction of a pion with a nucleon is one of the simplest
processes involving  a Goldstone boson of spontaneous chiral
symmetry breaking and a baryon state. It, thus, provides a
particularly sensitive probe of the nonperturbative low-energy regime
of quantum chromodynamics (QCD). For elastic pion--nucleon scattering close to threshold,
the relative momentum $k$ is small and the scattering
amplitude is dominated by the $S$ wave. Its threshold
behavior is characterized by the scattering length,
%
\begin{equation}
  a_0^I
  =
  \lim_{k\to0}\frac{\tan\delta_0^I(k)}{k},
  \qquad
  k\cot\delta_0^I(k)
  =
  \frac{1}{a_0^I}
  +\mathcal O(k^2),
  \label{eq:scattering_length_definition}
\end{equation}
where $\delta_0^I$ is the $S$-wave phase shift in the isospin
channel $I$. In the isospin-symmetric limit, the $N\pi$ system can
have $I=\tfrac12$ or $I=\tfrac32$, giving two independent
scattering lengths, $a_0^{1/2}$ and $a_0^{3/2}$, from which one
defines the isoscalar and isovector combinations
\begin{equation}
  a^{+}
  =
  \frac{a_0^{1/2}+2a_0^{3/2}}{3},
  \qquad
  a^{-}
  =
  \frac{a_0^{1/2}-a_0^{3/2}}{3}.
  \label{eq:isospin_combinations}
\end{equation}

Near threshold, the isovector amplitude $a^-$ is dominant and
is constrained at leading order by chiral symmetry,
whereas the much smaller isoscalar combination arises
from a cancellation between the two isospin channels.
Higher-order chiral and isospin-breaking corrections
are, therefore, particularly important for $a^+$
\cite{Baru:2011bw,Hoferichter:2015hva,Hoferichter:2016ocj},
while its small magnitude makes its  determination
sensitive to systematic shifts in the individual
isospin scattering lengths.

Phenomenologically, the pion--nucleon scattering lengths are determined
primarily from hadronic-atom measurements and low-energy scattering
data. The strong-interaction shift of the ground-state energy
of pionic hydrogen constrains the elastic $\pi^-p$
amplitude, while its width constrains the magnitude of
the charge-exchange amplitude $\pi^-p\to\pi^0n$,
where $p$ and $n$ denote the proton and neutron,
respectively. The latter constraint accounts for
radiative capture and isospin-breaking
corrections~\cite{Hoferichter:2023ptl}.
The energy shift of pionic deuterium provides an additional
constraint on the isoscalar amplitude~\cite{Baru:2011bw},
although its interpretation requires a controlled treatment of
few-body and isospin-breaking corrections.
Combining these measurements with improved Deser relations
and Roy--Steiner analyses leads to high-precision determinations
of the two isospin scattering lengths
\cite{Baru:2011bw,Hoferichter:2015hva,Hoferichter:2023ptl}.
The threshold amplitudes also enter the dispersive determination
of the pion--nucleon sigma term through the Cheng--Dashen
low-energy theorem
\cite{Hoferichter:2015dsa,Hoferichter:2016ocj}.
A calculation directly from QCD is therefore valuable both
as an independent test of the phenomenological analysis and
as a first principles nonperturbative benchmark for baryon chiral perturbation theory.

Lattice QCD provides  a determination through the
discrete finite-volume spectrum. The interaction shifts the energies
of the finite-volume $N\pi$ states away from their non-interacting
values, and these shifts can be related to the infinite-volume phase
shifts and scattering lengths using Lüscher's finite-volume
formalism~\cite{Luscher:1986pf,Luscher:1990ux}.  The maximally charged
$p\pi^+$ state has $I_3=\tfrac32$ and, thus, provides direct access to
the pure $I=\tfrac32$ channel. In the case of the $I_3=\tfrac12$, the
charged states $p\pi^0$ and $n\pi^+$ are linear combinations of the
$I=\tfrac12$ and $I=\tfrac32$ states. In the isospin-symmetric limit,
the two channels can be separated exactly by forming the appropriate
Clebsch--Gordan combinations.

Several lattice QCD studies have investigated elastic $N\pi$
scattering. Early calculations employed heavy pion masses,
restricted operator bases, or the quenched approximation
\cite{Fukugita:1994ve,Lang:2012db}, while subsequent studies extracted
$S$- and $P$-wave amplitudes from finite-volume spectra at
$M_\pi\simeq255\,\mathrm{MeV}$ and $M_\pi\simeq200\,\mathrm{MeV}$,
including $S$-wave scattering lengths in one or both isospin
channels~\cite{Silvi:2021uya,Bulava:2022vpq}.
Studies at or near the physical pion mass have determined the
$I=\tfrac32$ scattering length alongside the $\Delta(1232)$
resonance amplitude~\cite{Alexandrou:2023elk}, while a 
calculation using an ensemble at physical pion mass (physical point) investigated both isospin channels in the context
of nucleon electric polarizabilities~\cite{Wang:2023omf}.
These advances motivate complementary determinations of both
isospin scattering lengths using different lattice
discretizations, together with detailed assessments of
excited-state and finite-temporal-extent effects.

In this work, we determine the $S$-wave $N\pi$ scattering lengths in
the $I=\tfrac12$ and $I=\tfrac32$ channels using a 
MILC ensemble with clover valence quarks on a HISQ sea  and pion mass close to its physical value~\cite{MILC:2012znn}.  We extract
the interaction energy shifts using the ratio method explained in the next section, assessing their
stability under variations of the temporal fit ranges. We convert
them into scattering lengths through the near-threshold finite-volume
expansion. In order to investigate excited-state and wrap-around
contributions, we additionally carry out complementary correlated fits
to the single-hadron and $N\pi$ correlators.  

Our results enable
comparisons with phenomenology and previous lattice QCD  calculations,
providing first-principles information on low-energy pion--nucleon
dynamics near the physical point. Furthermore, determining both
isospin scattering lengths constrains the small isoscalar combination
$a^+$ which, as mentioned, is an important threshold input to
dispersive determinations of the pion--nucleon sigma term.

The remainder of this paper is organized as follows: In
Sec.~\ref{sec:lattice_methodology} we describe the parameters of the gauge ensemble analyzed and the
valence-quark setup employed in this work, the single- and two-hadron
interpolating operators and their smearing, their projection onto
definite isospin, the evaluation of the Wick contractions, and the
extraction of the finite-volume energy shifts using the ratio method
and simultaneous correlated fits; in
Sec.~\ref{sec:scattering_length_extraction}, we relate the energy
shifts to the scattering lengths through the near-threshold expansion
of L\"uscher's quantization condition; in Sec.~\ref{sec:results} we
present our results on the single-hadron masses, the interaction
energy shifts, and the scattering lengths, which we compare with
phenomenological and other lattice QCD determinations; 
in Sec.~\ref{sec:conclusions}, we give our conclusions.

\section{Lattice methodology}
\label{sec:lattice_methodology}

We use the near-physical-point \texttt{a09m130} gauge ensemble
generated by the MILC Collaboration with $N_f=2+1+1$ flavors
of highly improved staggered quarks (HISQ) in the
sea~\cite{MILC:2012znn}. Its parameters are listed in
Table~\ref{tab:ensembles}. Following
Ref.~\cite{Bhattacharya:2015wna}, we employ Wilson--clover
valence fermions on HYP-smeared gauge links, with the light
quark mass tuned to give a pion mass close to the HISQ
Goldstone-pion mass. This mixed-action setup is nonunitary
at finite lattice spacing.


\begin{table}[t]
\centering
\caption{
Parameters of the MILC gauge ensemble \texttt{a09m130}~\cite{MILC:2012znn}
used in this work, with $N_f$=2+1+1 flavors of HISQ sea quarks.
The columns give: the lattice size $(L/a)^3\times (T/a)$ in lattice units;
the lattice spacing $a$; the spatial extent $L$ in physical units;
the HISQ Goldstone-pion mass $M_\pi^{\mathrm{sea}}$; the
valence pion mass $M_\pi^{\mathrm{val}}$ obtained in this work with
clover quarks on the HISQ ensemble; the product $M_\pi L$, computed using $M_\pi^{\mathrm{val}}$;
and the number of gauge configurations $N_{\rm cfg}$.
The uncertainty quoted for our pion mass is statistical only.
}
\label{tab:ensembles}
\begin{ruledtabular}
\begin{tabular}{ccccccc}
\multirow{2}{*}{$(L/a)^3\times (T/a)$}
& $a$
& $L$
& $M_\pi^{\mathrm{sea}}$
& $M_\pi^{\mathrm{val}}$
& \multirow{2}{*}{$M_\pi L$}
& \multirow{2}{*}{$N_{\rm cfg}$} \\
& [fm]
& [fm]
& [MeV]
& [MeV]
&
& \\
\hline
$64^3\times96$
& $0.0871(6)$
& $5.57$
& $128.2(1)$
& $140.6(1)$
& $3.97$
& $1418$
\end{tabular}
\end{ruledtabular}
\end{table}


\subsection{Single- and two-hadron interpolating operators}
\label{subsec:interpolators}

Following the strategy of Ref.~\cite{Alexandrou:2023elk}, adapted here
to near-threshold $S$-wave $N\pi$ scattering, we construct the nucleon
interpolating fields as
\begin{align}
 O_p^\alpha(x)
 &=
 \epsilon^{abc}
 \big[u^{a\mathrm{T}}(x)C\gamma_5d^b(x)\big]
 u^{c,\alpha}(x),
 \\
 O_n^\alpha(x)
 &=
 \epsilon^{abc}
 \big[d^{a\mathrm{T}}(x)C\gamma_5u^b(x)\big]
 d^{c,\alpha}(x),
\end{align}
where $a,b,c$ denote color indices, $\alpha$ is a Dirac index,
and $C$ is the charge-conjugation matrix. The pion interpolating
fields are
\begin{align}
 O_{\pi^+}(x)
 &=
 \bar d(x)\gamma_5u(x),
 \\
 O_{\pi^0}(x)
 &=
 \frac{1}{\sqrt{2}}
 \left[
 \bar u(x)\gamma_5u(x)
 -
 \bar d(x)\gamma_5d(x)
 \right].
\end{align}
Single-hadron operators at zero momentum are obtained by summing
over the spatial coordinates,
\begin{equation}
 O_H(\vec 0,t)
 =
 \sum_{\vec x}O_H(\vec x,t),
 \qquad H=p,n,\pi^+,\pi^0.
\end{equation}
For the near-threshold analysis, we construct two-hadron operators
with the nucleon and pion separately projected to zero momentum,
\begin{equation}
 O_{N\pi}^{\alpha}(t)
 =
 O_N^{\alpha}(\vec 0,t)\,O_\pi(\vec 0,t)
 =
 \sum_{\vec x,\vec y}
 O_N^{\alpha}(\vec x,t)\,O_\pi(\vec y,t).
 \label{eq:Npi_operator}
\end{equation}
These operators have zero total momentum and are designed to
overlap with the near-threshold $N\pi$ states, transforming, after
projection onto negative parity, in the $G_{1u}$ irrep of
the double cover of the cubic group, which contains the
continuum $J^P=\tfrac12^-$ channel associated with $S$-wave
$N\pi$ scattering.

In order to improve the overlap of the interpolating operators with
the low-lying states, we apply gauge-covariant Gaussian smearing to
the quark fields entering them, following
Ref.~\cite{EuropeanTwistedMass:2008pab},
\begin{equation}
  q_{\mathrm{sm}}(\vec x,t)
  =
  \sum_{\vec y}
  \left[
    \left(1+\alpha_{\mathrm G}H\right)^{n_{\mathrm G}}
  \right]_{\vec x,\vec y}
  q(\vec y,t),
  \label{eq:gaussian_smearing}
\end{equation}
where the spatial hopping matrix is
\begin{equation}
  H_{\vec x,\vec y}(t)
  =
  \sum_{j=1}^{3}
  \left[
    U_j^{\mathrm{APE}}(\vec x,t)
    \delta_{\vec y,\vec x+a\hat{\jmath}}
    +
    U_j^{\mathrm{APE}\dagger}(\vec x-a\hat{\jmath},t)
    \delta_{\vec y,\vec x-a\hat{\jmath}}
  \right].
  \label{eq:smearing_hopping}
\end{equation}
The smearing is carried out independently on each time slice, using
$n_{\mathrm G}$=80 and $\alpha_{\mathrm G}$=1.0, with the spatial
links entering $H$ APE-smeared using $n_{\mathrm{APE}}$=50 and
$\alpha_{\mathrm{APE}}$=0.5. 

\subsection{Isospin projection}
\label{subsec:isospin_projection}

In the charged sector $I_3=\tfrac12$, the $p\pi^0$ and $n\pi^+$
operators can be combined into operators of definite isospin.
Using a consistent choice of hadron-field phases, we write
\begin{align}
 O_{N\pi}^{1/2,1/2}
 &=
 \frac{1}{\sqrt{3}}O_{p\pi^0}
 -
 \sqrt{\frac{2}{3}}O_{n\pi^+},
 \\
 O_{N\pi}^{3/2,1/2}
 &=
 \sqrt{\frac{2}{3}}O_{p\pi^0}
 +
 \frac{1}{\sqrt{3}}O_{n\pi^+}.
 \label{eq:isospin_projected_operators}
\end{align}
The maximally charged combination is purely $I=\tfrac32$,
\begin{equation}
 O_{N\pi}^{3/2,3/2}=O_{p\pi^+}.
\end{equation}

Isospin is an exact symmetry for the  clover valence quarks on HISQ sea quarks, despite the mixed-action discretization, since the light
up- and down-quark masses are degenerate in both the sea and valence
sectors. We construct the definite-isospin correlation functions
through the corresponding linear combinations of Wick contractions,
without requiring separate evaluations of the charge-basis
correlators, and analyze the $I=\tfrac12$ and $I=\tfrac32$ correlation
functions independently to determine their near-threshold energy
shifts and scattering lengths.

\subsection{Correlation functions}
\label{subsec:correlation_matrices}

For each isospin channel, we calculate the zero-momentum
Euclidean two-hadron correlation function
\begin{equation}
 C_{N\pi}^{I,I_3}(t)
 =
 \operatorname{Tr}_{D}
 \left[
 \Gamma_0\,
 \left\langle
 O_{N\pi}^{I,I_3}(t)\,
 \overline{O}_{N\pi}^{I,I_3}(0)
 \right\rangle
 \right].
 \label{eq:Npi_correlator}
\end{equation}
With consistently normalized operators, exact isospin symmetry
makes this correlator independent of $I_3$ within each multiplet.
In particular,
\begin{equation}
 C_{N\pi}^{3/2,1/2}(t)
 =
 C_{N\pi}^{3/2,3/2}(t).
\end{equation}
We therefore suppress the $I_3$ label below and write
$C_{N\pi}^{I}(t)$, with $I=\tfrac12$ or $I=\tfrac32$.
As in Eq.~\eqref{eq:Npi_operator}, the nucleon and pion
are separately projected to zero momentum. The trace is
taken over the remaining nucleon Dirac indices, with
\begin{equation}
 \Gamma_0=\frac{1+\gamma_4}{2}.
 \label{eq:unpolarized_projector}
\end{equation}
In the case of the product of the standard nucleon interpolator
and a pseudoscalar pion interpolator, this choice selects the
negative-parity $N\pi$ channel, consistent with $S$-wave
scattering at zero total momentum.

For our analysis, we use one $N\pi$
interpolating operator in each isospin channel and, thus, analyze
single correlation functions rather than a variational correlation
matrix. The nucleon and pion two-point functions are calculated
separately, entering the ratio analysis and the simultaneous
correlated fits of Sec.~\ref{subsec:spectrum_extraction}.

\begin{figure}
 \includegraphics[width=0.4\textwidth]{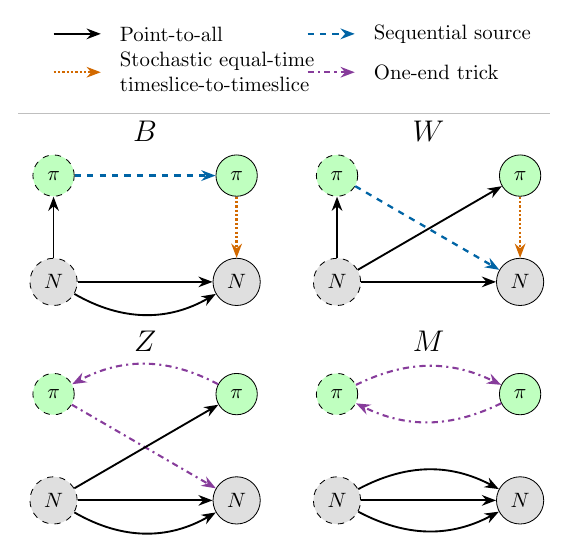}
 \caption{
Topologies of quark contractions contributing to the
$N\pi\to N\pi$ two-point correlation functions, labeled
$B$, $W$, $Z$, and $M$. Gray and green circles denote
nucleon and pion interpolating operators, respectively,
and directed lines represent quark propagation. Dashed node outlines identify source operators.
 }
 \label{fig:Npi_contractions}
\end{figure}

We evaluate the Wick contractions using a combination of point-to-all,
sequential-source, and stochastic timeslice-to-timeslice propagators,
with point-to-all propagators employed for quark lines originating at
the fixed source position.
In Fig.~\ref{fig:Npi_contractions} we show the quark-line
contraction topologies contributing to the $N\pi\to N\pi$
correlation functions. As mentioned, the definite-isospin
correlators are obtained by combining these contractions with
the appropriate flavor coefficients, retaining all contributions
required by the chosen interpolating operators and isospin
projections.

In the case of quark lines constrained by a composite nucleon--pion
contraction, we use the sequential-source method, in which the
appropriate contractions are assembled into a sequential source that
is then inverted separately for each of its three color and four spin
components. One complete sequential propagator, thus, requires
$3\times4=12$ Dirac inversions for every chosen sequential-source
structure, rather than a single inversion. 

The spatially extended quark lines are estimated stochastically with
time dilution. For noise vectors $\eta^{[r]}$ and temporal dilution
projectors $P_t$, one defines
\begin{equation}
 \eta^{[r,t]}
 =
 P_t\eta^{[r]},
 \qquad
 D\phi^{[r,t]}
 =
 \eta^{[r,t]}
\end{equation}
with the corresponding estimator
\begin{equation}
 D^{-1}
 \simeq
 \frac{1}{N_r}
 \sum_{r,t}
 \phi^{[r,t]}\eta^{[r,t]\dagger}.
\end{equation}

In the present contractions, this estimator provides spatial
all-to-all propagation within an individual time slice, supplying
the spatial sums required to project the nucleon and pion
independently to zero momentum. More precisely, we require the
equal-time blocks $D^{-1}(\vec x, t;\vec y, t)$ for arbitrary
spatial points $\vec x$ and $\vec y$, separately for
$t/a=0,\ldots,N_t-1$, where $T=N_ta$ and the estimator should, thus, be understood as
a collection of timeslice-to-the-same-timeslice estimators rather
than a fully unrestricted all-to-all estimator connecting every
source time to every sink time. The paired pion propagators are 
evaluated using the one-end trick with stochastic timeslice
sources, following the construction described in
Ref.~\cite{Boucaud:2008xu,McNeile:2006bz,Foster:1998vw}.

We use 200 source positions and 12 stochastic sources per
gauge configuration. Statistical uncertainties are estimated
using aligned jackknife samples with bin size one, preserving
correlations among the nucleon, pion, and $N\pi$ correlators.
This choice is supported by binning tests, which show no
statistically significant increase in the estimated
uncertainties over the bin sizes examined.


\subsection{Finite-volume energy shifts}
\label{subsec:spectrum_extraction}
In order to determine the near-threshold $N\pi$ interaction energy
shifts using the ratio method~\cite{Detmold:2015qwf,Alexandrou:2023elk},
we construct, for each isospin channel, the zero-momentum ratio
\begin{equation}
 R_{N\pi}^{I}(t)=\frac{C_{N\pi}^{I}(t)}{C_N(t)C_\pi(t)}.
 \label{eq:ratio_definition}
\end{equation}

At sufficiently large source--sink separations and temporal
extent, such that excited-state and wrap-around contributions
are suppressed, the single-hadron exponential factors cancel
in the ratio, leaving
\begin{equation}
 R_{N\pi}^{I}(t)\simeq A_R^{I}e^{-\Delta E_I t},
 \qquad
 \Delta E_I=E_{N\pi}^{I}-M_N-M_\pi,
 \label{eq:ratio_asymptotic}
\end{equation}
where $M_\pi\equiv M_\pi^{\rm val}$ denotes the valence
pion mass, with the superscript omitted below.
We extract $\Delta E_I$ from correlated linear fits,
\begin{equation}
 \log R_{N\pi}^{I}(t)=\log A_R^{I}-\Delta E_I t,
 \label{eq:log_ratio_fit}
\end{equation}
and examine its stability under variations of the fit interval.
The ratio retains the correlations among the three
correlators, which can improve the precision of the small
energy shift. However, cancellations among excited-state 
contributions can produce an apparent plateau before 
ground-state dominance is established, while wrap-around 
effects need not cancel in the ratio.


To investigate excited-state and wrap-around contributions,
we fit $C_N$, $C_\pi$, and $C_{N\pi}$ simultaneously using
a conspiracy-model parametrization adapted from
two-nucleon studies
\cite{BaryonScattering:2025ziz,BaryonScattering:2026voj}.
Including one effective excitation in each
single-hadron channel, we write
\begin{align}
 C_N(t)
 &= A_N\sum_{n=0}^{1}r_{N,n}^2 e^{-E_{N,n}t},
 \\
 C_\pi(t)
 &= A_\pi\sum_{m=0}^{1}r_{\pi,m}^2
 \left[
 e^{-E_{\pi,m}t}+e^{-E_{\pi,m}(T-t)}
 \right],
\end{align}
where $r_{N,0}=r_{\pi,0}=1$,
$E_{N,0}=M_N$, $E_{\pi,0}=M_\pi$,
$E_{N,1}=M_N+\Delta_N$, and
$E_{\pi,1}=M_\pi+\Delta_\pi$, with excitation gaps
$\Delta_N,\Delta_\pi>0$. The two-hadron correlator is
parametrized as
\begin{align}
 C_{N\pi}(t)
 &= A_{N\pi}\sum_{n,m=0}^{1}r_{nm}^2
 e^{-[E_{N,n}+E_{\pi,m}+\delta_{nm}]t}
 \nonumber\\
 &\quad+
 \sum_{n=0}^{1}B_n
 e^{-E_{N,n}t-M_\pi(T-t)},
 \qquad r_{00}=1.
 \label{eq:conspiracy_Npi}
\end{align}
The ground-state interaction energy shift is
$\Delta E_I=\delta_{00}$, while the remaining interaction shifts
$\delta_{10}$, $\delta_{01}$, and $\delta_{11}$ and the two-hadron
overlap ratios $r_{nm}$ are independent fit parameters, the latter
fitted independently of the single-hadron overlap ratios.



With $T/L=1.5$ and $M_\pi T\simeq5.96$, pion wrap-around
effects are less suppressed than for $T/L=2$ at the same
spatial volume and pion mass. These contributions involve
a forward-propagating ground-state or excited nucleon
and a backward-propagating ground-state pion.
The excited-nucleon contribution can matter at early times,
whereas the ground-state contribution grows relative to
the forward signal approximately as $e^{-M_\pi(T-2t)}$.
We retain both terms with independent amplitudes
$B_0$ and $B_1$, which may have either sign, and no
two-hadron interaction shift in their exponents.

Backward propagation of both pion states is retained in
$C_\pi$, whereas wrap-around contributions involving an
excited pion in $C_{N\pi}$ and backward baryon contributions
are omitted. Including the excited-pion wrap-around terms
in test fits left the extracted energy shifts essentially
unchanged over the examined intervals, while their amplitudes
remained numerically unresolved.


This parametrization shares the single-hadron excitation energies
across the correlators and accommodates cancellations between excited
contributions in $C_{N\pi}$ and $C_NC_\pi$.  

We fit the three correlators simultaneously over a common
time interval using the full covariance matrix, retaining
correlations between channels. To stabilize the excited-state
parameters, we introduce ten Gaussian priors.
For each excitation gap $\Delta_h$, with $h=N,\pi$, we use
\begin{equation}
 \log(a\Delta_h)
 \sim \mathcal{N}\!\left(
 \log[2aM_\pi^{\mathrm{ref}}],\,0.5^2
 \right),
\end{equation}
where $aM_\pi^{\mathrm{ref}}=0.062071$ is a fixed reference
value. The five excited overlap ratios
$r_{N,1}$, $r_{\pi,1}$, $r_{10}$, $r_{01}$, and $r_{11}$
have Gaussian priors with mean one and width $0.25$.
The three differences $\delta_{nm}-\delta_{00}$, with
$(n,m)=(1,0),(0,1),(1,1)$, have Gaussian priors with
mean zero and width $0.01$ in lattice units. 
These priors constrain rather than fix the excited-state
parameters. The logarithmic parametrization ensures positive 
excitation gaps, while the gap priors favor a characteristic 
hadronic excitation scale.
The interaction-shift priors allow deviations from the 
ground-state shift on a scale substantially larger 
than the extracted energy shifts.
Their numerical specifications are modeling choices, whose
influence is assessed by varying the prior standard deviations
and the central excitation-gap scale, as discussed in
Sec.~\ref{sec:results}.

No Gaussian priors are imposed on the ground-state masses
$M_N$ and $M_\pi$, the amplitudes $A_N$, $A_\pi$, and
$A_{N\pi}$, the shift $\delta_{00}$, or the wrap-around
amplitudes $B_0$ and $B_1$. In particular, the sign of
$\Delta E_I=\delta_{00}$ remains unconstrained.
Identical prior specifications are used in both isospin
channels and the fit quality and extracted energy shifts 
are reported in Table~\ref{tab:conspiracy_quality}.

We examine the dependence of the extracted shifts on
the fit interval, prior specifications, and wrap-around contributions,
comparing them with the ratio-method results and obtaining a
complementary assessment of model sensitivity. For the simultaneous
fits, the covariance matrix and prior specifications are held 
fixed during the jackknife refits.

\section{Scattering-length extraction}
\label{sec:scattering_length_extraction}

We relate the finite-volume interaction energy shifts to the
$S$-wave scattering lengths using the near-threshold expansion
of L\"uscher's quantization condition, treating, as mentioned,
the $I=\tfrac12$ and $I=\tfrac32$ channels independently.

For an elastic $N\pi$ state at zero total momentum, the energy
$E$ defines the relative momentum through
\begin{equation}
 k^2(E)
 =
 \frac{
 \left[E^2-(M_N+M_\pi)^2\right]
 \left[E^2-(M_N-M_\pi)^2\right]
 }{4E^2}.
\end{equation}
Neglecting higher partial waves, the finite-volume
quantization condition reads
\begin{equation}
 k\cot\delta_0(k)
 =
 \frac{2}{\sqrt{\pi}L}
 Z_{00}(1;q^2),
 \qquad
 q=\frac{kL}{2\pi},
 \label{eq:single_channel_Luscher}
\end{equation}
where $L$ is the spatial extent and $Z_{00}$ is the
analytically continued L\"uscher zeta function, with the
relation also applying to levels below threshold,
for which $k^2<0$.

We adopt the scattering-length convention
\begin{equation}
 k\cot\delta_0(k)
 =
 \frac{1}{a_0}
 +\frac12 r_0 k^2
 +\mathcal O(k^4),
 \label{eq:ere_scattering_length}
\end{equation}
where $r_0$ is the effective range, which we cannot independently
constrain, because only one near-threshold level is determined in each
isospin channel.  In this convention, a weak attractive interaction
gives a positive scattering length and a negative ground-state energy
shift.

For the near-threshold level continuously connected to
the noninteracting zero-momentum $N\pi$ state, the
large-volume expansion gives
\begin{equation}
 \Delta E_{N\pi}
 =
 -\frac{2\pi a_0}{\mu_{N\pi}L^3}
 \left[
 1+c_1\frac{a_0}{L}
 +c_2\left(\frac{a_0}{L}\right)^2
 \right]
 +\mathcal O(L^{-6}),
 \label{eq:threshold_expansion}
\end{equation}
with
\begin{equation}
 \mu_{N\pi}
 =
 \frac{M_NM_\pi}{M_N+M_\pi},
 \,
 c_1=-2.837297,
 \,
 c_2=6.375183.
\end{equation}
This expansion assumes $|a_0|/L\ll1$ and omits
exponentially suppressed finite-volume corrections.
Effective-range and relativistic corrections first
contribute at the omitted order.
We use this relation to convert the measured energy
shifts into scattering lengths.

\section{Results}
\label{sec:results}

\begin{figure}
 \centering
 \includegraphics[width=\linewidth]{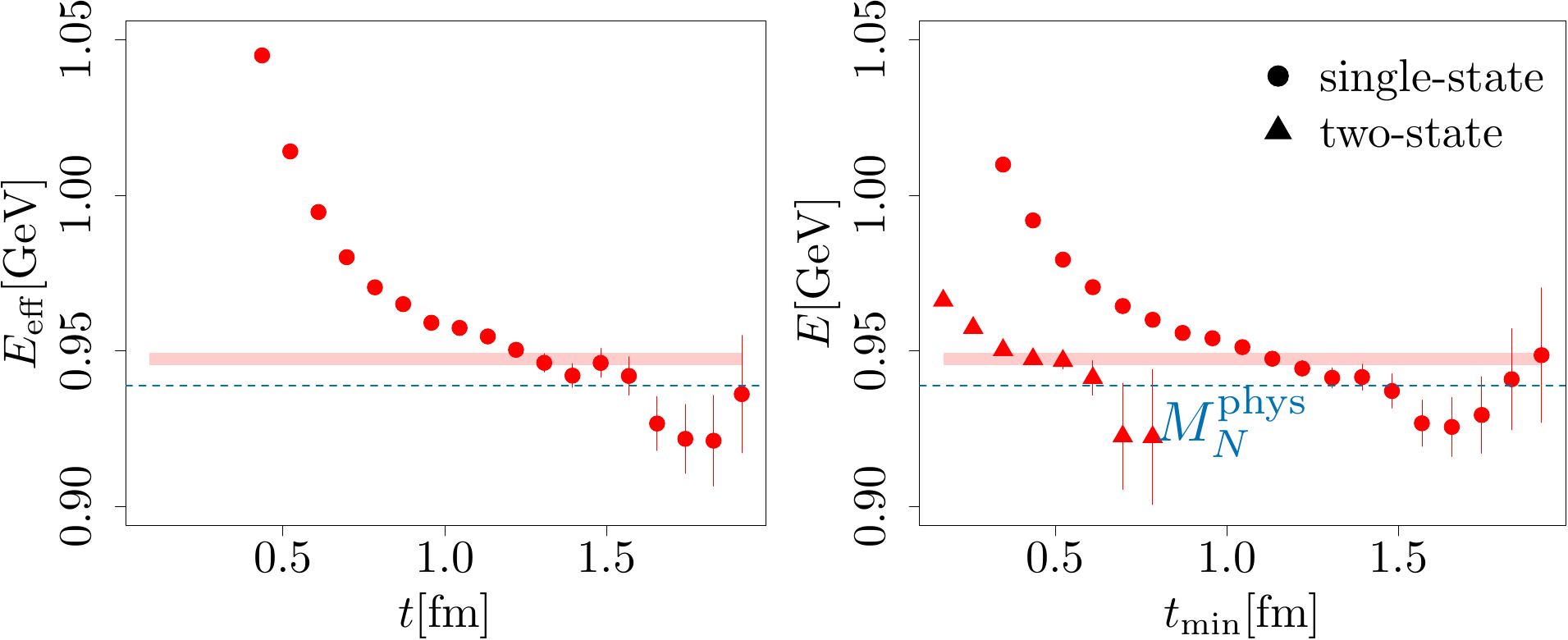}
 \includegraphics[width=\linewidth]{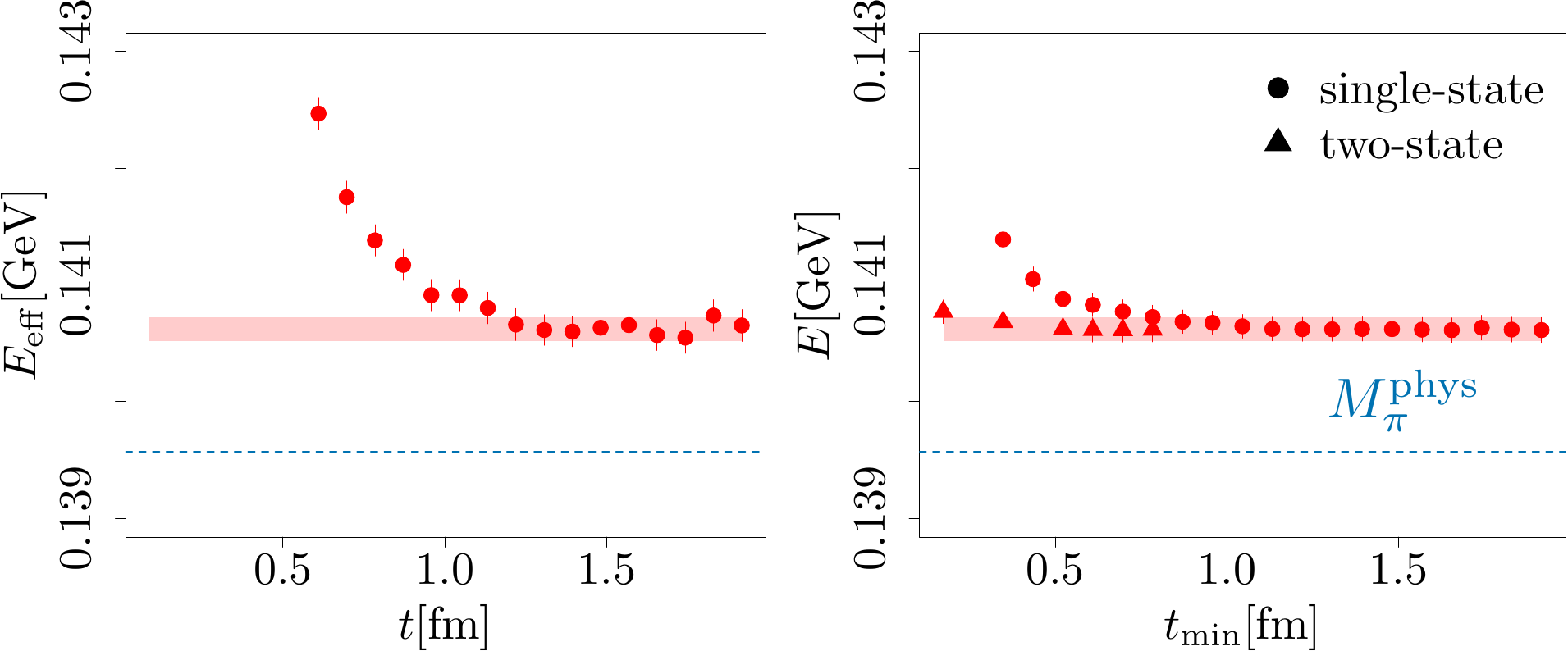}
 \caption{ Nucleon (top row) and pion (bottom row) effective masses 
   and fit stability  for the MILC ensemble analyzed. The left panels show the
   effective masses versus Euclidean time, and the right panels show
   the fitted masses versus $t_{\min}$. Filled circles and triangles denote
   single- and two-state fits, respectively.  Dashed blue lines indicate
   the physical isospin-averaged nucleon mass and charged-pion
   mass. Red bands show the selected results and their statistical
   uncertainties.  }
\label{fig:single_hadron_fits_milc}
\end{figure}

In Fig.~\ref{fig:single_hadron_fits_milc}, we show the nucleon
and pion effective masses, together with the stability of the
extracted masses under variations of the minimum fit time
$t_{\min}$. The maximum fit time is fixed at
$t_{\max}=2.61\,\mathrm{fm}$ for the nucleon and
$t_{\max}=T/2=4.18\,\mathrm{fm}$ for the pion.

As can be seen, the selected intervals lie in regions
where the effective masses exhibit plateaus and the fitted masses
remain consistent under nearby changes of the fit range, yielding
$M_N$=0.948(2)~GeV and $M_\pi$=140.6(1)~MeV. The ratio method relies
on the statistical quality of the nucleon and pion correlators and
their correlations with the $N\pi$ correlator, while the extracted
masses enter the conversion of the energy shifts into scattering
lengths and provide a consistency check on the simultaneous correlator
fits.

\begin{figure}
 \centering
 \includegraphics[width=\linewidth]
 {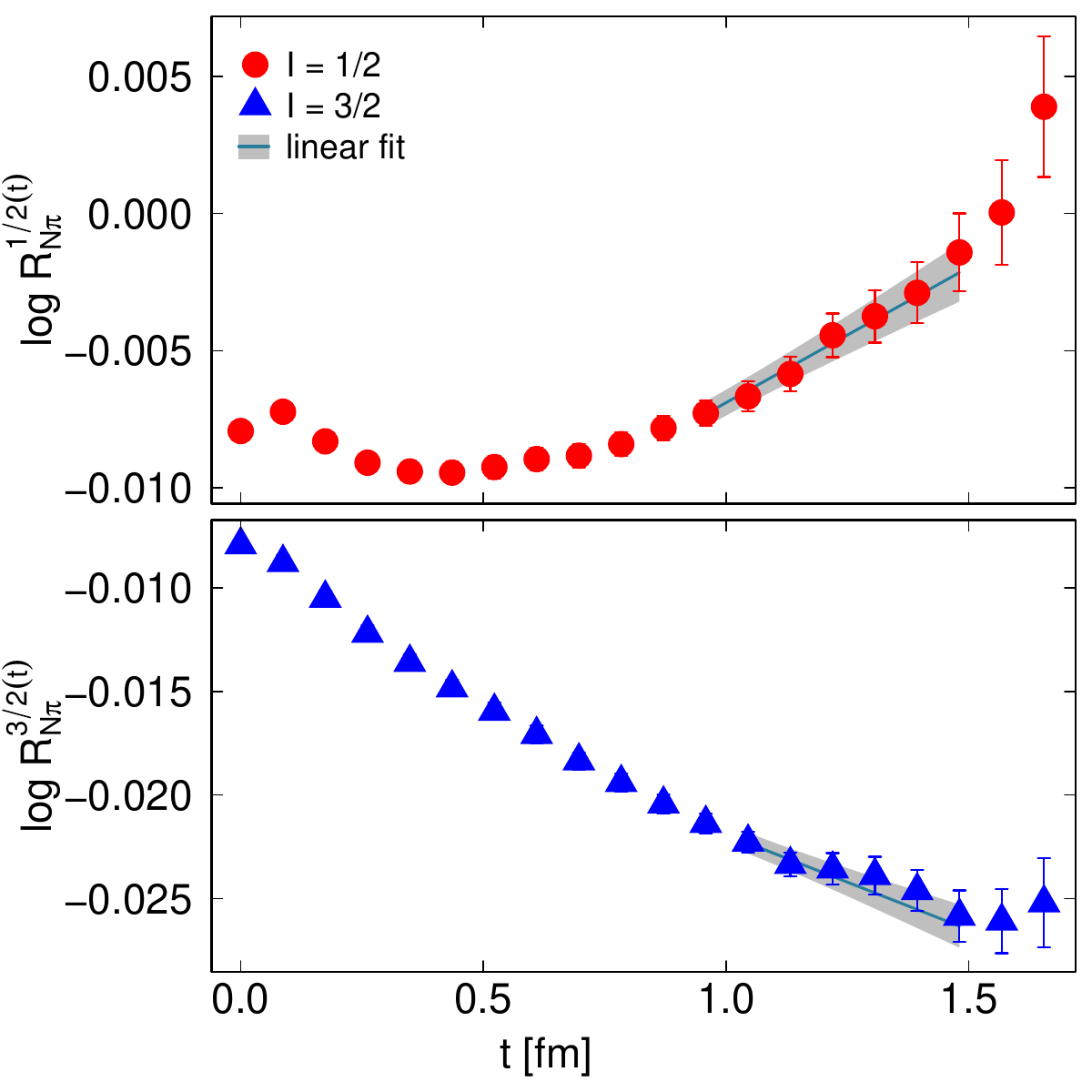}
 \caption{ Correlated linear fits to $\log R^{I}_{N\pi}(t)$ in the
   $I=\tfrac12$ (upper panel, circles) and $I=\tfrac32$ (lower panel,
   triangles) channels. Solid lines show the fits over the selected
   time intervals, 
     and shaded bands indicate the
   pointwise $1\sigma$ uncertainties obtained from the jackknife fit
   samples. The interaction energy shift is given by the negative
   fitted slope. 
     }
 \label{fig:ratio}
\end{figure}

In Fig.~\ref{fig:ratio} we show representative correlated linear
fits of Eq.~\eqref{eq:log_ratio_fit} for both isospin channels,
extracting the interaction energy shifts directly from the ratio
rather than subtracting the fitted single-hadron masses from a
separately determined two-hadron energy. As can be seen, in the
$I=\tfrac12$ channel the increasing logarithmic ratio corresponds to
a negative energy shift, consistent with an attractive near-threshold
interaction, whereas the decreasing ratio in the $I=\tfrac32$ channel
gives a positive energy shift, consistent with repulsion. We note
that these finite-volume shifts characterize the near-threshold
interaction but do not, by themselves, establish the presence
or absence of a bound-state pole. The selected fit intervals, 
interaction energy shifts and fit qualities are summarized in
Table~\ref{tab:ratio_fit_results}.

\begin{table}[t]
\centering
\caption{
Selected correlated linear fits to $\log R_{N\pi}^{I}(t)$.
Energy-shift uncertainties are statistical.
The conversion to MeV uses $a=0.0871\,\mathrm{fm}$,
without including the scale-setting uncertainty.
}
\label{tab:ratio_fit_results}
\begin{ruledtabular}
\begin{tabular}{cccc}
$I$ & $[t_{\min}/a,t_{\max}/a]$
& $\Delta E_I$ [MeV] & $\chi^2/\mathrm{dof}$ \\
\hline
$\tfrac12$ & $[11,17]$ & $-1.95(36)$ & $3.17/5$ \\
$\tfrac32$ & $[12,17]$ & $\phantom{-}1.81(39)$ & $7.73/4$ \\
\end{tabular}
\end{ruledtabular}
\end{table}

\begin{figure}
 \centering
 \includegraphics[width=\linewidth]{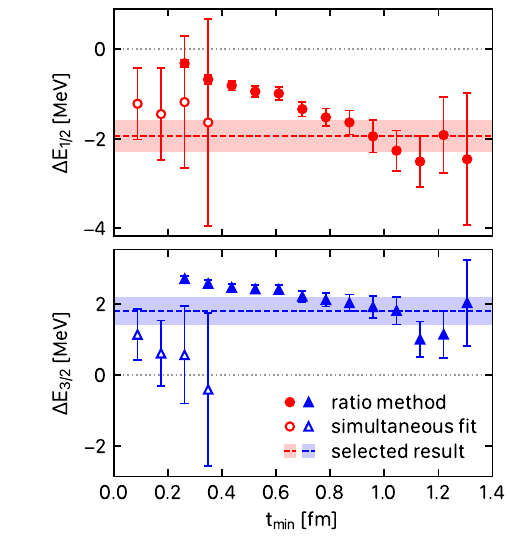}
 \caption{ Fit-range dependence of the $S$-wave $N\pi$ interaction
   energy shifts. The upper and lower panels show the $I=\tfrac12$ and
   $I=\tfrac32$ channels, respectively, with red circles and blue
   triangles as in Figs.~\ref{fig:ratio}
   and~\ref{fig:scattering_length_stability}. Filled symbols denote
   ratio-method results, while open symbols show the simultaneous
   conspiracy fits including excited-state and wrap-around contributions.
   Horizontal bands indicate the selected ratio-method results and their
   statistical uncertainties, and dotted lines mark zero.  }
 \label{fig:status1}
\end{figure}

To assess the fit-range dependence, we repeat the ratio analysis
while varying $t_{\min}$. Figure~\ref{fig:status1} compares the
resulting energy shifts with those obtained from the simultaneous
correlated conspiracy fits described in
Sec.~\ref{subsec:spectrum_extraction}. Although fit-range stability
provides an initial check, cancellations among excited-state
contributions can produce an apparent plateau, and wrap-around effects
need not cancel between the numerator and denominator.
The simultaneous fits provide a complementary investigation of
these effects. They yield larger statistical uncertainties and
are compatible with the ratio-method results, although this
compatibility alone does not establish ground-state dominance
or exclude residual contamination in the ratio analysis.

Table~\ref{tab:conspiracy_quality} provides the corresponding
fit-quality information. The earliest intervals exhibit large
$\chi^2_{\rm data}$ values, which decrease substantially as the
first time slices are excluded. Over the intervals with improved
data descriptions, the simultaneous-fit energy shifts are
compatible with zero in both isospin channels and therefore do
not independently resolve the signs of the interactions.
The prior contributions remain sizable, motivating a separate
assessment of sensitivity to the prior specifications.

We assess prior sensitivity at $t_{\min}/a=4$ and
$t_{\max}/a=27$ using ten prior specifications per
isospin channel, including the baseline. We separately
halve and double the Gaussian standard deviations of
the log-gap, overlap, and interaction-shift priors.
We also vary the central excitation-gap scale from
$2M_\pi^{\mathrm{ref}}$ to $M_\pi^{\mathrm{ref}}$
and $4M_\pi^{\mathrm{ref}}$, and test doubling all
prior standard deviations simultaneously.

Varying the interaction-shift priors changes $\Delta E_I$
by less than $0.07\,\mathrm{MeV}$. Doubling all prior
standard deviations shifts $\Delta E_{1/2}$ and
$\Delta E_{3/2}$ by $-0.47\,\mathrm{MeV}$ and
$-0.75\,\mathrm{MeV}$, respectively, and increases their
jackknife statistical errors by approximately $16\%$
and $21\%$. Tighter log-gap and overlap priors produce
larger changes and increase $\chi^2_{\rm data}$.
All tested changes in the extracted energy shifts are
smaller than the baseline statistical errors, although
paired jackknife differences reveal sensitivity to some
prior choices. These tests support using the simultaneous
fits as a complementary check, while showing that their
prior dependence must be considered in a more precise
determination.

\begin{table}[t]
\centering
\caption{
Fit-range dependence of the simultaneous correlator fits with
$t_{\max}/a=27$, 18 parameters, and 10 Gaussian priors.
The nominal data degrees of freedom are $\nu=3n_t-18$ ($n_t$ counts the timeslices included in the fit).
Data and prior contributions are reported separately;
$\chi^2_{\rm data}/\nu$ is a descriptive quantity for these
prior-constrained fits. Energy shifts are in MeV, with
jackknife uncertainties.
}
\label{tab:conspiracy_quality}
\begingroup
\footnotesize
\setlength{\tabcolsep}{2.5pt}
\begin{tabular}{cccccc}
\hline\hline
$t_{\min}/a$
& $\nu$
& $\chi^2_{\rm data}$
& $\chi^2_{\rm prior}$
& $\chi^2_{\rm data}/\nu$
& $\Delta E_I$ [MeV] \\
\hline
\multicolumn{6}{c}{$I=\tfrac12$} \\
\hline
1 & 63 & 624.89 & 41.29 & 9.92 & $-1.22(80)$ \\
2 & 60 & 298.44 & 37.93 & 4.97 & $-1.45(1.03)$ \\
3 & 57 &  92.05 & 35.09 & 1.61 & $-1.18(1.47)$ \\
4 & 54 &  34.52 & 34.03 & 0.64 & $-1.64(2.31)$ \\
5 & 51 &  37.27 & 23.19 & 0.73 & $-4.17(5.85)$ \\
\hline
\multicolumn{6}{c}{$I=\tfrac32$} \\
\hline
1 & 63 & 621.47 & 41.32 & 9.86 & $1.14(71)$ \\
2 & 60 & 294.72 & 38.23 & 4.91 & $0.61(92)$ \\
3 & 57 &  88.30 & 35.41 & 1.55 & $0.57(1.37)$ \\
4 & 54 &  30.12 & 34.45 & 0.56 & $-0.41(2.16)$ \\
5 & 51 &  33.88 & 22.72 & 0.66 & $-5.43(5.83)$ \\
\hline\hline
\end{tabular}
\endgroup
\end{table}

\begin{figure}
 \centering
 \includegraphics[width=\linewidth]{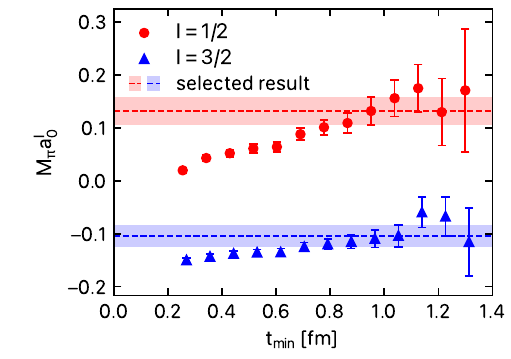}
 \caption{
Fit-range dependence of the dimensionless $S$-wave $N\pi$
scattering lengths $M_\pi a_0$ obtained from the ratio-method
energy shifts using the near-threshold finite-volume expansion.
Red circles and blue triangles denote the $I=\tfrac12$ and
$I=\tfrac32$ channels, respectively, slightly shifted horizontally
for visibility. Horizontal bands indicate the selected results and their
statistical uncertainties.
 }
 \label{fig:scattering_length_stability}
\end{figure}

\begin{table*}[t]
\centering
\caption{
Comparison of the dimensionless $S$-wave pion--nucleon scattering
lengths $M_\pi a_0^{I}$ obtained in this work with representative
phenomenological and lattice QCD determinations.
The first and second uncertainties, where both are given, are statistical
and systematic, respectively.
Results obtained at heavier-than-physical pion masses should not be
compared directly with the physical-point determinations because of the
pion-mass dependence of the threshold amplitudes.
$^*$Average of the pion masses 142.6(3) and 143.6(9)~MeV of the two
ensembles used in Ref.~\cite{Wang:2023omf}, as given in
Ref.~\cite{Ma:2023kfr}.
}
\label{tab:piN_scattering_lengths}
\begin{tabular}{lD{.}{.}{3.6}D{.}{.}{1.8}D{.}{.}{2.12}l}
\hline\hline
Determination
& \multicolumn{1}{c}{$M_\pi$ [MeV]}
& \multicolumn{1}{c}{$M_\pi a_0^{1/2}$}
& \multicolumn{1}{c}{$M_\pi a_0^{3/2}$}
& Method
\\
\hline
This work
& 140.6(1)
& 0.131(27)
& -0.103(21)
& Ratio method and Lüscher threshold expansion
\\

Hoferichter et al.\ \cite{Hoferichter:2015hva}
& 139.57
& 0.1698(20)
& -0.0863(18)
& Pionic atoms and Roy--Steiner analysis
\\

Wang et al.\ \cite{Wang:2023omf}
& 143\rlap{$^*$}
& 0.157(31)
& -0.104(18)
& Lattice QCD, GEVP and Lüscher method
\\

Alexandrou et al.\ \cite{Alexandrou:2023elk}
& 139
& \multicolumn{1}{c}{---}
& -0.13(4)
& Lattice QCD, ratio method and Lüscher analysis
\\

Bulava et al.\ \cite{Bulava:2022vpq}
& 200
& 0.142(22)
& -0.2735(81)
& Lattice QCD, finite-volume spectrum and ERE
\\

Silvi et al.\ \cite{Silvi:2021uya}
& 255.4(1.6)
& \multicolumn{1}{c}{---}
& 0.057(67)(45)
& Lattice QCD, global $S$- and $P$-wave analysis
\\
\hline\hline
\end{tabular}
\end{table*}

\begin{figure}
 \centering
 \includegraphics[width=\linewidth]{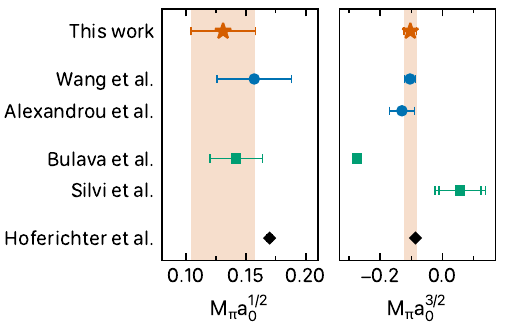}
 \caption{ The scattering lengths $M_\pi a_0^{1/2}$ (left) and $M_\pi
   a_0^{3/2}$ (right) of Table~\ref{tab:piN_scattering_lengths}.  We
   compare our result (star and vertical bands) to lattice QCD
   determinations at near-physical pion masses (circles) and at
   heavier-than-physical pion masses (squares), as well as the
   phenomenological determination (diamonds). Where two uncertainties
   are given, the inner error bar is statistical and the outer one is
   the statistical and systematic uncertainties added in
   quadrature.
   }
 \label{fig:comparison}
\end{figure}

We convert the selected ratio-method energy shifts into scattering
lengths using Eq.~\eqref{eq:threshold_expansion}, showing in
Fig.~\ref{fig:scattering_length_stability} the resulting scattering
lengths as functions of $t_{\min}$.
In Table~\ref{tab:piN_scattering_lengths} and
Fig.~\ref{fig:comparison} we compare our
selected scattering lengths with representative phenomenological
and lattice QCD determinations.
The phenomenological values of Ref.~\cite{Hoferichter:2015hva} are
obtained from a Roy--Steiner-equation analysis of $\pi N$ scattering
constrained by the level shifts and width of pionic hydrogen and the
level shift of pionic deuterium.
Wang et al.~\cite{Wang:2023omf} employ two ensembles of $N_f$=2+1
domain-wall fermions at the physical pion mass, with lattice spacings
of about 0.19 and 0.14~fm and $L\simeq4.6$~fm, and determine both
scattering lengths from a combined fit to the energy shifts of the
two ensembles, extracted using a GEVP.
Alexandrou et al.~\cite{Alexandrou:2023elk} employ an ensemble of
$N_f$=2+1+1 twisted-mass clover fermions at the physical pion mass,
with $a$=0.080~fm and $L$=5.1~fm, and obtain $M_\pi a_0^{3/2}$ from
the threshold expansion of the Lüscher quantization condition as part
of a study of the $\Delta(1232)$ channel.
Bulava et al.~\cite{Bulava:2022vpq} employ an ensemble of $N_f$=2+1
$O(a)$-improved Wilson fermions at $M_\pi\simeq200$~MeV and obtain both
scattering lengths from effective-range-expansion fits to the
finite-volume spectra in the rest and moving frames.
Silvi et al.~\cite{Silvi:2021uya} employ an ensemble of $N_f$=2+1
clover-improved Wilson fermions at $M_\pi$=255~MeV, with
$a$=0.116~fm and $L$=2.79~fm, and determine $M_\pi a_0^{3/2}$ together
with the $\Delta(1232)$ resonance parameters from a global fit to the
$I=\tfrac32$ finite-volume spectrum.

Our results are statistically compatible with the
near-physical-point determinations in both channels.
The largest difference is with the phenomenological
$I=\tfrac12$ result, at approximately $1.4$ standard
deviations.

The simultaneous determination of both isospin scattering
lengths allows us to assess the statistical precision required
for a pion--nucleon sigma-term extraction. Using the linearized
Roy--Steiner relation~\cite{Hoferichter:2016ocj}, we propagate
the uncertainties of the dimensionless scattering lengths
$x_I=M_\pi^{\mathrm{phys}}a_0^I$, where
$M_\pi^{\mathrm{phys}}=139.57039\,\mathrm{MeV}$ specifies
their units. The resulting statistical variance is
\begin{align}
 s_{\sigma,\mathrm{stat}}^2
 &= c_{1/2}^2s_{1/2}^2+c_{3/2}^2s_{3/2}^2
 \nonumber\\
 &\quad+2c_{1/2}c_{3/2}\rho\,s_{1/2}s_{3/2},
 \label{eq:sigma_precision}
\end{align}
with $c_{1/2}=242\,\mathrm{MeV}$ and
$c_{3/2}=874\,\mathrm{MeV}$.
Here $s_I$ denotes the statistical uncertainty of $x_I$,
and $\rho$ is the correlation coefficient between the
two isospin determinations. After expressing the scattering 
lengths in units of $M_\pi^{\mathrm{phys}}=139.57039\,\mathrm{MeV}$, 
our aligned jackknife analysis gives $s_{1/2}=0.02641$,
$s_{3/2}=0.02055$, and $\rho=0.73245$, yielding
$s_{\sigma,\mathrm{stat}}\simeq23.1\,\mathrm{MeV}$.

Assuming $N^{-1/2}$ scaling and unchanged statistical
efficiency and correlations, achieving a statistical
uncertainty of $2$--$3\,\mathrm{MeV}$ would require approximately
$60$--$135$ times more independent measurements.
This estimate concerns statistical precision only and
does not include uncertainties associated with the
dispersive relation, finite-volume effects, discretization,
 or residual correlator contamination.

\section{Conclusions}
\label{sec:conclusions}

We determine the $S$-wave $N\pi$ scattering lengths in
the $I=\tfrac12$ and $I=\tfrac32$ channels using
Wilson--clover valence quarks on a HISQ gauge ensemble
generated by the MILC Collaboration near the physical
pion mass. Interaction energy shifts are extracted from
correlated fits to ratios of two-hadron and single-hadron
correlation functions and converted into scattering lengths
through the near-threshold finite-volume expansion.
We obtain $M_\pi a_0^{1/2}=0.131(27)$ and
$M_\pi a_0^{3/2}=-0.103(21)$, with statistical
uncertainties, consistent with phenomenology and previous
near-physical-point lattice determinations.

We examine the fit-range dependence and compare the ratio
analysis with simultaneous correlator fits incorporating
effective excited states and wrap-around contributions.
These fits provide a complementary check of contamination
that may be concealed by cancellations in the ratio.
The extracted shifts are compatible with the ratio-method
results, although their larger statistical uncertainties
and sensitivity to the prior specifications limit the
strength of this check. Further constraints on excited-state
and wrap-around contributions would improve the assessment
of residual contamination.

Determining both isospin channels also provides access
to the small isoscalar scattering length and allows us
to assess the precision required for a pion--nucleon
sigma-term determination through the Roy--Steiner relation.
Achieving a statistical precision of a few MeV would require
roughly an order-of-magnitude reduction in the present
statistical errors, corresponding to approximately two
orders of magnitude more independent measurements at
unchanged statistical efficiency and correlations.
The present calculation uses a single spatial volume and
lattice spacing. Additional volumes and lattice spacings,
together with improved control of correlator contamination,
are needed to assess finite-volume, discretization, and
mixed-action effects and establish a controlled comparison
with phenomenology.

\begin{acknowledgments}
We thank the MILC Collaboration for making the gauge ensemble
used in this work available.

C.A., G.K., Y.L., S.P., and F.P. acknowledge partial
support from the projects 3D-nucleon
(EXCELLENCE/0421/0043), IMAGE-N (EXCELLENCE/0524/0459),
MuonHVP (EXCELLENCE/0524/0017), PulseQCD
(EXCELLENCE/0524/0269), Baryon8 (EXCELLENCE/0524/0001),
RobustSigma (EXCELLENCE/0925/0325), DeNuTrA
(EXCELLENCE/0524/0455), LENA-QCD
(POST-DOC/0925 - ROandOther/0180), and partonWF
(VISION ERC/0525/0010), funded by the European Regional
Development Fund and the Republic of Cyprus through
the Cyprus Research and Innovation Foundation.

C.A. acknowledges support from the European Union's
Horizon MSCA Doctoral Networks programme under Grant
Agreement No.~101072344, project AQTIVATE
(Advanced computing, QuanTum algorIthms and data-driVen
Approaches for science, Technology and Engineering).

We gratefully acknowledge the Gauss Centre for
Supercomputing e.V.\ (\url{https://www.gauss-centre.eu})
for providing computing time through the John von Neumann
Institute for Computing (NIC) on JUWELS, JUWELS
Booster~\cite{JUWELS-BOOSTER}, and JUPITER Booster
at the J\"ulich Supercomputing Centre (JSC).
We also acknowledge computing time granted on Piz Daint
and Alps at the Swiss National Supercomputing Centre
(CSCS) under projects s1174 and lp139.

The open
source software packages R~\cite{R-base}, hadron~\cite{hadron} and 
QUDA~\cite{Clark:2009wm,Babich:2011np,Clark:2016rdz} have
been used.

\end{acknowledgments}
\bibliographystyle{apsrev4-2}
\bibliography{refs}
\end{document}